\documentclass{article}
\usepackage[T1]{fontenc}
\usepackage{graphicx}
\newcommand{\algscale}{0.85} 
\usepackage{microtype}
\usepackage{graphicx}
\usepackage{subfigure}
\usepackage{booktabs}
\usepackage{amsmath,amssymb}
\usepackage{array}
\usepackage{xurl}
\usepackage{hyperref}

\usepackage[accepted]{mlsys2025}
\makeatletter
\renewcommand{\Notice@String}{Preprint.}
\makeatother
\newcommand{\sys}{StallRelay}
\mlsystitlerunning{StallRelay: Separating Stall Detection from Recovery}

\begin{document}
\twocolumn[
\mlsystitle{StallRelay: Separating Stall Detection from Recovery in Distributed Training}
\begin{mlsysauthorlist}
\mlsysauthor{Zeyu Liu}{ucas}
\mlsysauthor{Yunquan Zhang}{ict}
\mlsysauthor{Wenguang Chen}{tsinghua}
\mlsysauthor{Guangming Tan}{ucas}
\mlsysauthor{Xiang Gao}{zjlab}
\mlsysauthor{Boyang Zhang}{ucas}
\mlsysauthor{Jun Sun}{zjlab}
\mlsysauthor{Fangming Liu}{hust}
\mlsysauthor{Daning Cheng}{ict}
\end{mlsysauthorlist}

\mlsysaffiliation{ucas}{University of the Chinese Academy of Sciences, China}
\mlsysaffiliation{ict}{Institute of Computing Technology, Chinese Academy of Sciences, China}
\mlsysaffiliation{tsinghua}{Tsinghua University, China}
\mlsysaffiliation{zjlab}{Zhejiang Lab, China}
\mlsysaffiliation{hust}{Huazhong University of Science and Technology, China}

\mlsyscorrespondingauthor{Daning Cheng}{chengdaning@ict.ac.cn}
\mlsyskeywords{Distributed training, hang detection, monitoring, recovery interfaces}
\vskip 0.3in
\begin{abstract}
Distributed training can hang with processes alive but iterations stalled. Diagnosing such hangs requires combining training progress, communication, and device execution state, yet the monitors themselves can fail: a missing observation treated as a fault triggers needless restarts; treated as normal, it hides lost coverage. Recovery, in turn, depends on what only the application knows: training phase, checkpoints, and restart cost. We present StallRelay, which decouples layered, system-level hang detection from application-side recovery. StallRelay correlates heartbeats, phase-aware progress, collective participation, parameter consistency, host-call status, and device-queue completion; each rule is evaluated as satisfied, unsatisfied, or unknown, and work-state verdicts whose source has failed become unknown. Events carry run identity, target instance, evidence validity, and coverage; the application verifies them, then waits, diagnoses, or requests a restart, with handlers isolated in separate processes so that detection and recovery run independently. We implement and evaluate StallRelay on NVIDIA A800 GPUs and Ascend 910B4 NPUs. On real text training on A800, StallRelay's notification latency for main-thread and data-loader pauses is comparable to progress timeouts, the NCCL watchdog, and NVRx, and it additionally reports a SUM/MAX reduce-op mismatch in a metrics all-reduce, not reported by the compared configurations, at a median latency of 68.6 ms. Ablations show that over-budget work and unavailable observation are detected independently; 14 checkpoint-based group restarts reproduce the uninterrupted reference state; and point estimates of throughput reduction are 0.04–1.17\% across the measured configurations.
\end{abstract}
]
\printAffiliationsAndNotice{}

\section{Introduction}
\label{sec:intro}
Distributed training can fail to complete its next iteration even when its processes remain alive.
A stall in data loading, host execution, communication, or device work can leave other ranks waiting at synchronization points; liveness and heartbeats therefore do not establish training progress.
Handling these stalls requires runtime observations that correlate progress, host calls, communication, and device execution across ranks.
Yet deeper instrumentation alone is insufficient: signals describe different states, their sources can fail, and recovery depends on application-specific state and constraints.
We ask what a detector must report---its observations, supporting evidence, and uncertainty---so that an application can decide how to recover independently.

Each signal has a limited scope.
Continuing heartbeats establish only that publication is active; unchanged progress from a valid source shows that no new iteration completion has been observed, without locating the blockage.
A host API call returning does not imply that the corresponding device work has completed.
If a completion-query thread stops updating, the result is missing evidence, not evidence of unfinished work.
Treating this gap as a stall can cause unnecessary restart, while treating it as healthy conceals a loss of monitoring.
For each rule, a detector must distinguish whether its condition holds, does not hold, or is unknown.
Missing, stale, or insufficient evidence makes the judgment unknown; unknown establishes neither normal operation nor failure.

System-level monitoring can correlate ranks, devices, communication groups, and operation sequences across processes and access runtime state.
Requiring every training job to implement this logic duplicates effort.
Applications instead know their training phase, parallel layout, checkpoint availability, and the costs of waiting or restarting.
The same timeout may justify waiting for a long operation, collecting diagnostics, or restarting the training group.
Because recovery can roll back work, consume resources, and disrupt training, monitoring should report evidence while leaving the action to the application.

This separation requires events with target identity and evidence scope, beyond a Boolean alarm.
After restart, a new process can reuse a rank, so consumers must distinguish delayed old-instance events and recognize judgments with inadequate evidence.
Handlers may also block, crash, or exit after requesting an external action.
Detection must continue independently, and handler exit cannot certify renewed training progress.
Identity, explicit uncertainty, and execution isolation thus define the monitoring--recovery interface.

We present \sys{}, which combines layered three-valued rules, an application-facing event contract, and isolated recovery execution.
The rules check publication, progress, communication participation, host calls, and queue completion, making dependent work-state judgments unknown when a required source is lost.
Events preserve run and target identities, source sequences, evidence, freshness, and coverage.
The contract defines deduplication, age checks, instance validation, and history-gap handling, without guaranteeing root-cause identification, cross-source causal order, or recovery completion.
Application handlers execute in separate processes with persistent invocation records; unconfirmed side effects remain undetermined.
The default handler logs events, while external launchers perform restart or rescheduling.

Applications report phase boundaries, record completion markers in actual training queues, declare operation budgets, and supply current process mappings for strict instance validation.
CUDA and Ascend share the event representation while exposing the observations supported by each backend.

We evaluate \sys{} on NVIDIA A800 GPUs and Ascend 910B4 NPUs.
An A800 ablation shows that removing completion evidence loses both queue-overrun and unavailable-observation events; removing query-health checks alone loses only the latter.
In WikiText-2 Transformer training on A800, \sys{}, progress timeouts, the NCCL watchdog, and NVIDIA Resiliency Extension (NVRx) v0.6.0 step sections report main-thread and data-loading pauses near the same 2~s budget.
\sys{} offers no latency advantage, but additionally reports a metric-reduction mismatch at a median of 68.6~ms while training continues.
Independent normal validation with checkpointing and evaluation exceeds two job-hours without alarms; a separate ablation causes normal checkpoint and evaluation windows to alarm under a uniform 2~s threshold.

Across six consumer types, median event delivery is 20.7--34.2~ms, and detection continues when handlers block or crash.
Instance validation rejects old-process events; age, run, and coverage checks reject invalid variants.
Applications use operation budgets to wait or request restart, retaining an unknown work state and withholding automatic restart when completion observations are unavailable.

Our contributions are: \textbf{Layered three-valued detection.}
Rules cover publication, progress, communication, host calls, and device execution, defining the scope and limits of each source and distinguishing conditions that hold, do not hold, or are unknown.
  \textbf{An event contract for independent recovery decisions.}
Run and instance identities, evidence validity, and coverage support validation, deduplication, and gap handling, with explicit guarantees and limitations.
  \textbf{Isolated recovery with CUDA and Ascend implementations.}
Persistent invocation state and undetermined-outcome handling support application policies, evaluated through handler failures, budget-based decisions, and checkpoint restart.

\begin{figure*}[ht]
\centering
\includegraphics[width=0.9\textwidth]{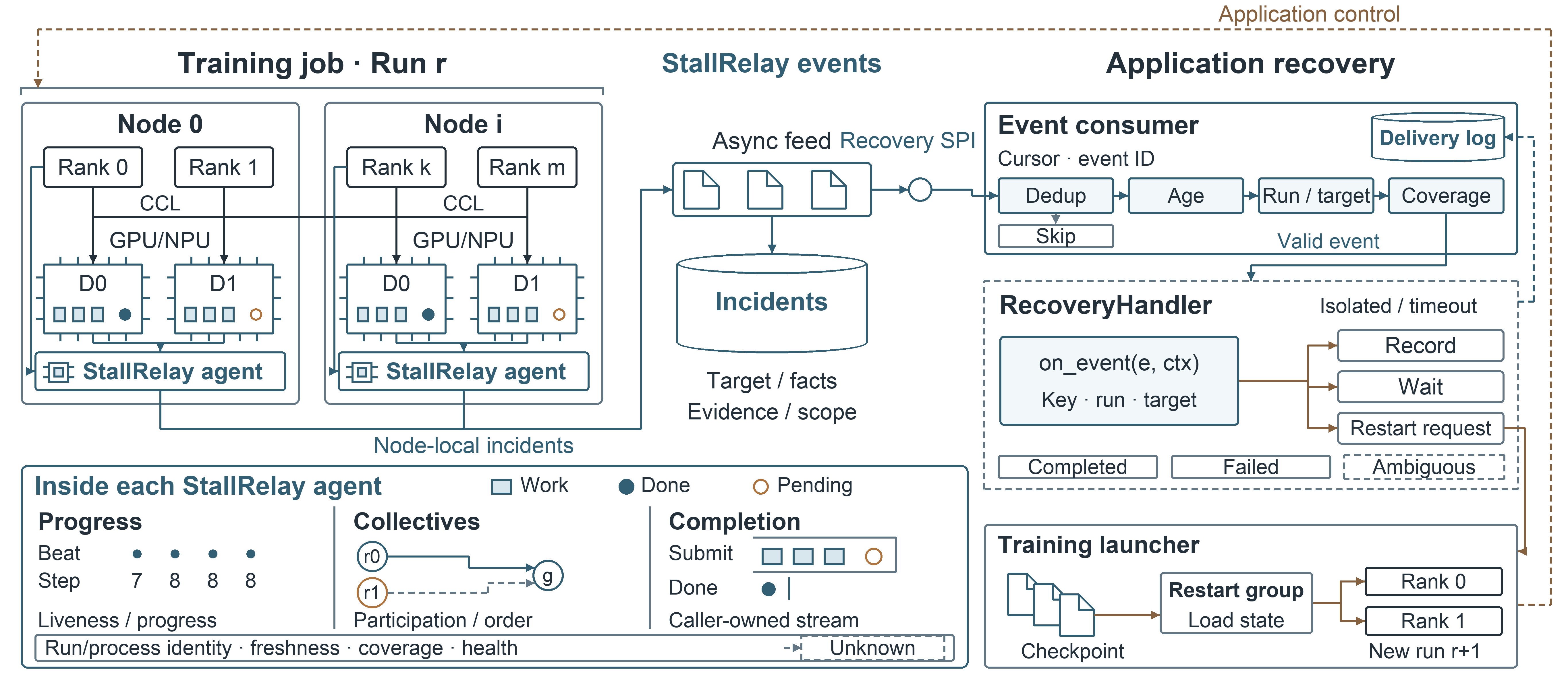}
\caption{\sys{} architecture and the monitoring--recovery interface. Blue denotes monitoring information and event delivery; brown denotes application control.}
\label{fig:architecture}
\end{figure*}

\section{Related Work}
\label{sec:related}
Runtime monitoring and diagnosis are established components of reliable training.
MegaScale combines monitoring with training optimization \cite{megascale2024}, Aegis studies production fault diagnosis \cite{aegis2025}, and PyTorch Flight Recorder records collectives for anomaly analysis \cite{flightrecorder}. NVRx and torchft explore modular training fault tolerance \cite{nvrx,torchft}.
Falcon and Pigeon study layered failure detection and application-facing failure information \cite{falcon2011,pigeon2013}.

Chandra and Toueg characterize unreliable failure detectors through completeness and accuracy \cite{chandra1996}.
Gray failures expose discrepancies between component monitoring and application impact \cite{grayfailure2017}.
These findings motivate interpreting reports within their evidence sources, validity, and coverage.

SuperBench proactively checks hardware for defects and performance degradation \cite{superbench2024}; TPUv4 resiliency infrastructure manages accelerator-cluster failures \cite{tpuv4resiliency2024}.
Both address reliability at the hardware and platform layers.

CheckFreq, GEMINI, and ByteCheckpoint optimize checkpoint saving, organization, and restoration \cite{checkfreq2021,gemini2023,bytecheckpoint2025}.
Bamboo and Oobleck support recovery through redundant computation and pipeline layouts, respectively \cite{bamboo2023,oobleck2023}.
\sys{} addresses the interface between system-level monitoring and application-defined recovery: run and instance identity, explicit evidence coverage and unknown states, and isolated handler execution.

\section{Methodology}
\label{sec:method}
\sys{} separates system-level monitoring from application-defined recovery.
Monitoring correlates process, communication, and device observations and reports whether each rule's condition holds, does not hold, or is unknown.
Applications combine these reports with training state, budgets, and control permissions to choose recovery actions.
Events and state interfaces connect the two sides; detection does not wait for isolated recovery handlers.

\subsection{System Architecture and Responsibilities}
\label{sec:architecture}
Training adapters provide records through SDK callbacks, log parsing, communication probes, and completion queries.
Node agents correlate these records, evaluate rules, and produce events and state snapshots.
An event receiver stores results and exposes query and consumption interfaces.
Separately deployed application consumers invoke recovery handlers, which select policies and request actions from external launchers or executors.

The detection loop reads records, updates state, evaluates rules, stores results locally, and enqueues events.
A background thread transmits records; detection waits for neither remote receipt nor recovery completion.
CUDA and Ascend share the event representation, with analysis limited to the observations available on each backend. Table~\ref{tab:responsibilities} defines the division of responsibility.
Monitoring reports conditions without restarting training or resetting devices.
Applications choose actions using operation budgets, checkpoints, parallel layouts, recovery costs, and platform permissions.

\begin{table*}[t]
\caption{Responsibilities of system-level monitoring and application-defined recovery.}
\label{tab:responsibilities}
\centering
\scalebox{0.85}{
\begin{tabular}{p{0.16\textwidth}p{0.36\textwidth}p{0.36\textwidth}}
\toprule
Stage & Provided by \sys{} & Application responsibility \\
\midrule
Monitoring and analysis & Correlate runtime information; report anomalies and judgment scope & Report training progress and phase boundaries; integrate required probes; record markers in actual training queues when enabling completion detection \\
Result delivery & Provide events, state, validation, and deduplication components & Deploy consumers; supply a current process mapping when required \\
Recovery decisions & Continue providing monitoring results & Select policies using budgets and checkpoints \\
Actions and confirmation & Provide isolated invocation components; continue monitoring & Invoke handlers, execute recovery, and verify results \\
\bottomrule
\end{tabular}}
\end{table*}

CUDA and Ascend share the queue-completion adapter.
The DDP example requires two imports and ten monitoring call sites for initialization, progress, markers, phase transitions, and closure.
Applications additionally supply launch configuration and, for strict validation, the current instance mapping.

\subsection{Observation Objects and Run Identity}
\label{sec:model}
\sys{} maps ranks, device indices or UUIDs, communication groups, and operation sequences to run-specific processes, devices, groups, and queues.
Recovery consumers can thus identify and validate the targets of detection reports. A job persists across launches; each launch receives a new run identity.
A publication instance associates a rank with its PID and device assignment.
The node registry stores basic objects, while adapters maintain group membership, operation sequences, and completion coverage.
Rebuilt communication groups require fresh record associations.

If Rank~0 restarts under the same rank, a delayed alarm must retain the previous run and process identity.
Run checks distinguish launches; strict instance validation also requires a current application-supplied mapping and sufficient target identity in the event.
Logical handles locate and associate objects; closing a handle ends its observation relationship.

\subsection{Layered Rules and Three-Valued Semantics}
\label{sec:detection}
The layers separately examine training progress, communication participation, host-call return, and device completion.
For each rule, valid evidence either establishes or excludes its condition.
Missing, invalid, or insufficiently covering evidence makes the judgment unknown.
Events, evidence, and snapshots express these three outcomes; an untriggered rule does not certify the entire job as healthy.

\subsubsection{Liveness and Training Progress}
Let $t_h$ be the agent's latest accepted heartbeat time, $t$ the current time, and $\tau_h$ the heartbeat budget.
When $t-t_h>\tau_h$, \sys{} reports publisher loss, which indicates a publication gap rather than confirmed process exit.
Expected ranks without a first valid record use a registration-wait budget. With a valid publication source, progress triggers when $a_s(t)>\tau_s$, where $a_s(t)$ is the phase-specific wait and $\tau_s$ its budget.
Ordinary training measures time since the last progress update; initialization measures the initial-progress wait; checkpointing and evaluation measure phase duration.
Integrated training information supplies phase boundaries.

Events retain phase, progress, wait, budget, and source type.
Step callbacks, parsed logs, and completion markers observe different boundaries: a submitted step need not have completed on the device.
Log-only integration reports progress silence separately from heartbeat loss.
Once publisher loss is confirmed, dependent progress judgments become unknown, since stale records cannot distinguish stalled training from missing reports.

\subsubsection{Communication Participation and Call State}
Rules match records by run, communication group, and operation sequence:
\textbf{missing participation} means some expected members have records but others remain unobserved beyond the window;
\textbf{parameter mismatch} means supported fields differ, including operation type, element count, data type, reduction operation, or root;
\textbf{pending host call} means entry is recorded but exit remains unobserved beyond budget.

Record gaps retain observed facts with coverage limits; an absent record alone cannot identify a faulty member.
A pending host call likewise cannot establish device-work completion.
A data-loading pause may first trigger missing participation at waiting peers.
The first event identifies the first satisfied rule, not necessarily the original blockage; parameter mismatches may occur without a stall. Matching requires records to reach the same analyzer.
Cross-node analysis therefore needs an aggregation adapter and remains limited to the nodes, members, and record types collected.

\subsubsection{Device Queue Completion}
The caller records a device event after work in an actual training queue; a background thread queries completion.
The marker covers only that queue and established dependencies.
An unrelated probe queue cannot certify training-queue progress.

Let $t_r$ be the successful marker-recording time, $t_q$ the latest valid query time, and $\tau_q,\tau_o$ the work and query-update budgets.
A valid incomplete result triggers a work-budget overrun when $t-t_q\leq\tau_o$, and $t-t_r>\tau_q$.
When $t-t_q>\tau_o$, \sys{} reports completion observation unavailable and marks the corresponding work state unknown.
The query thread, runtime call, or publication path may cause this gap. Finite work and a persistent stall can be indistinguishable within the observation window; recovery needs application budgets and subsequent evidence.
Sparse markers and a bounded pending-query queue avoid adding synchronization to every step by default.
Internal communication streams, multi-queue dependencies, and CUDA Graphs require explicit adaptation; basic integration does not establish their coverage.

Device-status collection is supplementary and runs in separate query processes.
The NVIDIA backend collects utilization, memory usage, temperature, and uncorrected ECC counts; the Ascend backend collects available status fields through \texttt{npu-smi}, leaving unsupported fields unavailable.
Temperature above the configured threshold or a nonzero reported error count raises a corresponding alarm; query failure or timeout reports collection unavailable.
These metrics do not establish queue completion.

\subsubsection{Detection Loop and Latency Components}
Algorithm~\ref{alg:detect} summarizes node-side processing.

\begin{algorithm}[!th]
\caption{Node-side layered detection and event delivery}
\label{alg:detect}
\scalebox{\algscale}{%
\begin{minipage}{\fpeval{1/\algscale}\linewidth}
\begin{algorithmic}[1]
\STATE \textbf{Input:} monitoring configuration, expected objects, adapter capabilities, and time budgets
\STATE \textbf{Output:} detection events and observation-state snapshots
\WHILE{the observation task has not ended}
\STATE Read the current monotonic time
\STATE Read bounded SDK, log, communication, and queue-completion records
\STATE Poll results from the independent device-query process
\STATE Check run identity, object instances, and record sequences by source
\STATE Update valid observations, object associations, and source states
\STATE Check source health for unestablished or missing updates
\FOR{each enabled work-state rule}
\STATE Check required capabilities, object matches, and evidence
\IF{evidence supports the corresponding judgment}
\STATE Evaluate the anomalous condition
\STATE Record that the condition holds or does not hold
\STATE Retain supporting evidence and its coverage
\ELSE
\STATE Mark unknown; identify insufficient evidence or coverage
\STATE Retain observed facts that remain valid
\ENDIF
\STATE Update events or snapshots as supported by the detector
\ENDFOR
\STATE Add run, target, source, and anomaly-instance information to new events
\STATE Store results locally and enqueue events in a bounded send queue
\STATE Wait for the next scan
\ENDWHILE
\STATE A background thread handles network transmission
\STATE Independent consumers and their child processes invoke recovery handlers
\end{algorithmic}
\end{minipage}}
\end{algorithm}
Each rule checks its own prerequisites; source failure does not stop rules supported by other valid sources.
Detection latency includes signal generation, collection, scanning, and local processing.
External notification adds transmission and consumption waits.
The scan interval is a checking frequency, not an end-to-end latency bound.

\subsection{Event Contract}
\label{sec:events}
Events report detected conditions; snapshots support checks of current observations.
Common fields identify the job, run, node, source, and source sequence.
Detector-specific fields identify the condition, target, and evidence.
Targets may be processes, groups, devices, or queues.
Evidence includes phase, membership, operation parameters, queue scope, waits, budgets, and observation gaps. Source instance and sequence identify an event and remain unchanged on retransmission.
Anomaly-instance identities associate reports retained by a detector.
End events or snapshots establish condition termination; communication and queue recurrences do not necessarily receive distinct anomaly-instance identities.

The contract guarantees stable retransmission identity for deduplication; run identity and conditional instance validation; event-specific source, freshness, and coverage information; and three-valued judgments expressed through events, evidence, and snapshots without treating stale evidence as current.
Strict instance validation requires an up-to-date application mapping.
It guarantees neither root-cause identification, global causal order, nor recovery completion.
The first event identifies the first satisfied rule, cursors express storage order, and neither handler return nor condition resolution alone proves renewed training progress.

Only open events passing deduplication, run, age, coverage, and enabled instance checks invoke handlers.
Insufficient coverage or required identity prevents invocation.
Filtered events remain queryable, and snapshots expose unknown states.

Anomaly status and recovery outcome remain separate.
Progress incidents explicitly end through condition resolution, object termination, instance change, or observation loss; communication and queue paths expose changes through events and snapshots.
Replacement or observation loss must not be interpreted as recovery of the original training run.

The receiver assigns cursors and retains bounded history.
On queue saturation, senders preferentially evict state records.
Total and alarm-specific counts for evictions and oversized-record rejections persist locally, but alarms can still be lost.
Consumers persist cursors.
A database-preserving restart retains service identity; reconstruction or a history gap pauses consumption until the application checks current state, explicitly accepts the gap, and resets its position.
Missing records are not reconstructed automatically. Local waits use same-host monotonic time.
Cross-node records retain source times and receipt order without subtracting monotonic clocks across hosts.
Remote event-age checks use wall-clock time and require synchronization within the configured tolerance.

\subsection{Application Recovery Policies and Isolated Execution}
\label{sec:recovery}
Applications use condition type, phase, checkpoints, and budgets to log, wait, collect diagnostics, or request external recovery.
\sys{} supplies generic consumers and isolated invocation; applications supply policies.

A handler implements the \texttt{on\_event} method defined by
\texttt{RecoveryHandler}.
The context includes run and process identity and an idempotency key.
The default handler only logs events.
One replaceable policy waits for completion within an application budget, requests restart after overrun if fresh evidence still shows the same incomplete marker, and retains unknown without directly restarting when queries fail.
It uses events and subsequent state, not injection labels.

Checkpoint recovery connects the handler, a separate request queue, and an external launcher.
The application rebuilds the training group and restores consistent model, optimizer, step, and data-position state.

Handlers run in consumer child processes.
Persisted start, return, failure, and timeout records prevent repeated automatic invocation for the same event.
If a handler times out or exits after requesting an action, its process status cannot establish whether the action occurred.
The result remains undetermined rather than being resolved through automatic retry; applications verify it through executor idempotency or state queries.
Subsequent training observations, not handler return, confirm recovery.

\section{Evaluation}
\label{sec:experiments}
We evaluate detection coverage, normal-operation behavior, overhead, and the application's ability to choose and execute recovery independently.

\subsection{Experimental Setup}
Experiments use NVIDIA A800 GPUs with PyTorch 2.6.0/CUDA 12.4 and 32~GiB Ascend 910B4 NPUs with PyTorch/torch\_npu 2.3.1/CANN 8.0.RC2.
Most use two-device DDP; additional runs use four A800 GPUs or two Ascend nodes.
Both backends provide training, communication, and completion observations.
Device-status collection is enabled on A800 and only in supplementary query-process trials on Ascend.
Workloads comprise a WikiText-2 byte-level Transformer for detector comparisons and external injection, a small MLP for controlled conditions and recovery, and a larger MLP and ResNet-18 for normal-operation and overhead measurements.
Non-Transformer inputs are pregenerated synthetic batches.

Metrics include detection counts, latency, normal-run alarms, throughput, and recovery-start time.
Mechanism latency runs from independently recorded injection activation to local event generation; comparisons end at external receipt of the first anomaly notification.
Mechanism observation windows extend through injection release plus 0.3~s.
Independent launches are run repetitions; windows within a job are within-run observations, with P50/P95 describing their distribution.
Overhead uses paired monitoring-on/off runs and 95\% confidence intervals.

\subsection{Detection Results and Ablations}
\label{sec:ablation-results}
\textbf{Conditions and results.}
The mechanism workload is a $256\rightarrow512\rightarrow64$ MLP with GELU, batch size 32 per rank, and SGD at 0.001.
Each condition is evaluated in three independently launched groups, with 10 windows per group after 10 warmup steps and randomized condition order, target rank, and pre-injection wait. Each platform contributes 330 windows.
Heartbeat and scan intervals are 0.1~s.
Progress, communication, queue, and query-loss budgets are 2~s; checkpoint and evaluation budgets are 8~s.
Host-call delay follows probe entry but precedes the communication call. Both platforms also submit approximately 4~s of finite work to the actual training queue.
Every training-side condition in Table~\ref{tab:input-baselines} produces its event in all 30 windows.
Heartbeat-only and progress-only baselines replay identical A800 records.

\begin{table*}[t]
\caption{Detection and identical-input ablations. P50/P95 latencies (s) run from injection activation to the specified event in controlled windows (30 per condition), or to the first local job-level event in external runs (five independent starts per condition). Listed events need not occur first in external runs. Heartbeat/progress columns count A800 replay windows with alarms; \textemdash{} denotes unmeasured settings.}
\label{tab:input-baselines}
\centering
\scalebox{0.9}{
\begin{tabular}{@{}p{0.18\textwidth}rrccp{0.19\textwidth}@{}}
\toprule
Injection condition & \shortstack{A800\\P50/P95} & \shortstack{Ascend\\P50/P95} & \shortstack{Heartbeat\\only} & \shortstack{Progress\\only} & Representative \sys{} event \\
\midrule
\multicolumn{6}{l}{Controlled training-side injection} \\
Main-thread pause & 2.013/2.049 & 1.982/2.046 & 0 & 30 & Progress stalled \\
Publisher stops updating & 1.993/2.046 & 1.987/2.034 & 30 & 30 & Publisher missing \\
Delayed communication participation & 2.100/2.144 & 2.112/2.143 & 0 & 30 & Missing participation \\
SUM/MAX mismatch & 0.044/0.099 & 0.065/0.098 & 0 & 0 & Communication parameter mismatch \\
Delayed host communication call & 2.114/2.153 & 2.085/2.142 & 0 & 30 & Communication call-span timeout \\
Completion queries stop updating & 2.028/2.076 & 2.021/2.071 & 0 & 0 & Completion observation unavailable \\
Finite device work exceeds budget & 2.049/2.097 & 2.046/2.103 & 0 & 0 & Queue work timeout \\
\midrule
\multicolumn{6}{l}{External injection} \\
Training process pause (SIGSTOP) & 1.983/2.064 & 1.999/2.048 & \textemdash & \textemdash & Publisher missing \\
Main-thread debugger pause & 2.042/2.074 & 2.018/2.069 & \textemdash & \textemdash & Progress stalled \\
DataLoader worker pause (SIGSTOP) & 2.223/2.255 & 2.065/2.116 & \textemdash & \textemdash & Progress stalled \\
Training process termination (SIGKILL) & 1.963/1.981 & 2.017/2.031 & \textemdash & \textemdash & Publisher missing \\
Device-status query process pause & 1.037/1.043 & 2.747/2.943 & \textemdash & \textemdash & Device query unavailable \\

\bottomrule
\end{tabular}}
\end{table*}

Timeout medians for the 2~s rules are close to their budgets; parameter mismatches require no timeout.
Updates preceding injection can yield measured delays slightly below the budget.
All five external runs per listed condition and platform produce events, and matched normal controls remain alarm-free.
Device-status query budgets are 1~s on A800 and 3~s on Ascend.
DataLoader latency includes depletion of prefetched batches.
Training completes after release in all three pause scenarios, with zero maximum cross-rank parameter difference.
For termination on A800, the native runtime reports errors earlier than \sys{}, at a median of 0.407~s.

\textbf{Contribution of each source.}
Heartbeats expose publisher loss; progress additionally reflects host pauses and communication waits; communication records expose participation, parameters, and call spans.
Device-status validation on A800 uses five runs each with simulated normal readings, high temperature, nonzero ECC, query failure, query timeout, or missing fields.
Local and received alarm types agree, with missing fields retained as null.
This validates collection and notification, not real hardware-failure detection. On publisher loss, 22 A800 and 19 Ascend windows first report stalled progress, then confirm loss approximately 0.10~s later.
These incidents end through observation loss; other windows report loss directly.
The sequence illustrates that an early timeout does not establish cause, and incident closure does not establish recovery. Stopped completion queries produce unavailable-observation events in all 30 windows per platform, without a target-rank queue timeout.
Removing completion evidence loses both stopped-query and delayed-queue events; removing only query-health checks loses the former while retaining all queue-delay detections.
Work waits and observation loss therefore require distinct reports. Some mechanism windows publish SDK progress from an auxiliary loop without new optimization steps, including during queue delay.
These results establish complementary completion evidence, not that actual optimization-step monitoring necessarily misses device waits.

\textbf{Cross-node and four-device runs.}
Two-node Ascend uses one 910B4 per node and central record aggregation.
The initialization budget is 10~s, then 2~s after the first reduction.
Three independent runs each of missing participation, mismatch, and delayed host call all produce their events.
Medians are 2.042, 0.008, and 2.054~s from central receipt of evidence, excluding transport.
Three four-device A800 participation-delay runs also produce the expected event.

\subsection{Comparison with Existing Detectors}
\label{sec:transformer-comparison}
\textbf{Workload and baselines.}
We train a four-layer causal Transformer on byte-level next-symbol prediction \cite{vaswani2017}.
It has approximately 13 million parameters, width 512, eight heads, feed-forward width 2048, context/vocabulary size 256, batch size 16 per rank, AdamW at $3\times10^{-4}$, and zero dropout.
The pipeline reads WikiText-2 files \cite{merity2017}, encodes on the CPU, and uses two DataLoader workers per rank, two prefetched batches per worker, pinned memory, and asynchronous transfers.

Baselines comprise a timeout on progress reported after actual optimization-step submission, PyTorch/NCCL watchdog, NVRx v0.6.0 step sections \cite{nvrx}, and full \sys{}.
\sys{} retains the mechanism configuration.
Progress and section budgets are 2~s normally and 8~s for slow phases; NVRx scans every 0.1~s without automatic restart.
The NCCL watchdog uses a 2~s communication timeout, no additional distributed debug checks, and Flight Recorder timeout dumps \cite{flightrecorder}.
Other configurations use a 180~s NCCL fallback.

All configurations share training code and match seeds, data order, target rank, and injection position within each device pair.
Randomized interleaving and five repetitions on each of two pairs give 10 independent launches per method and scenario.

\textbf{Scenarios and timing.}
After 10 warmup steps, each run tests normal operation, a main-thread pause, a data-loading pause, or a metric-reduction mismatch: 160 runs total.
Normal runs last approximately 30~s with checkpoint saves, file synchronization, and evaluation.
Pauses last 4~s at measurement step 41.
Worker pauses coordinate with the requested batch so prefetch cannot hide the entire wait.
Mismatch assigns SUM and MAX to a loss-metric reduction without changing gradient reductions.

A same-host monotonic clock timestamps external receipt: log lines for NCCL/NVRx and event-file reads for \sys{}/progress, polled every 0.01~s.
The window covers injection plus 0.3~s.

\begin{table}[t]
\caption{Real-text Transformer comparison: 10 independent launches per method and scenario. Latency is the median time to the first anomaly notification.}
\label{tab:transformer-comparison}
\centering
\scalebox{0.65}{
\begin{tabular}{lrrr}
\toprule
Method & \shortstack{Main-thread pause\\latency (s)} & \shortstack{Data-loading pause\\latency (s)} & \shortstack{Metric-reduction\\mismatches detected} \\
\midrule
Progress timeout & 2.061 & 2.064 & 0/10 \\
NCCL watchdog & 2.048 & 2.053 & 0/10 \\
NVRx section & 2.028 & 2.007 & 0/10 \\
\sys{} & 2.049 & 2.061 & 10/10 \\
\bottomrule
\end{tabular}}
\end{table}

\begin{figure*}[t]
\centering
\includegraphics[width=0.9\textwidth]{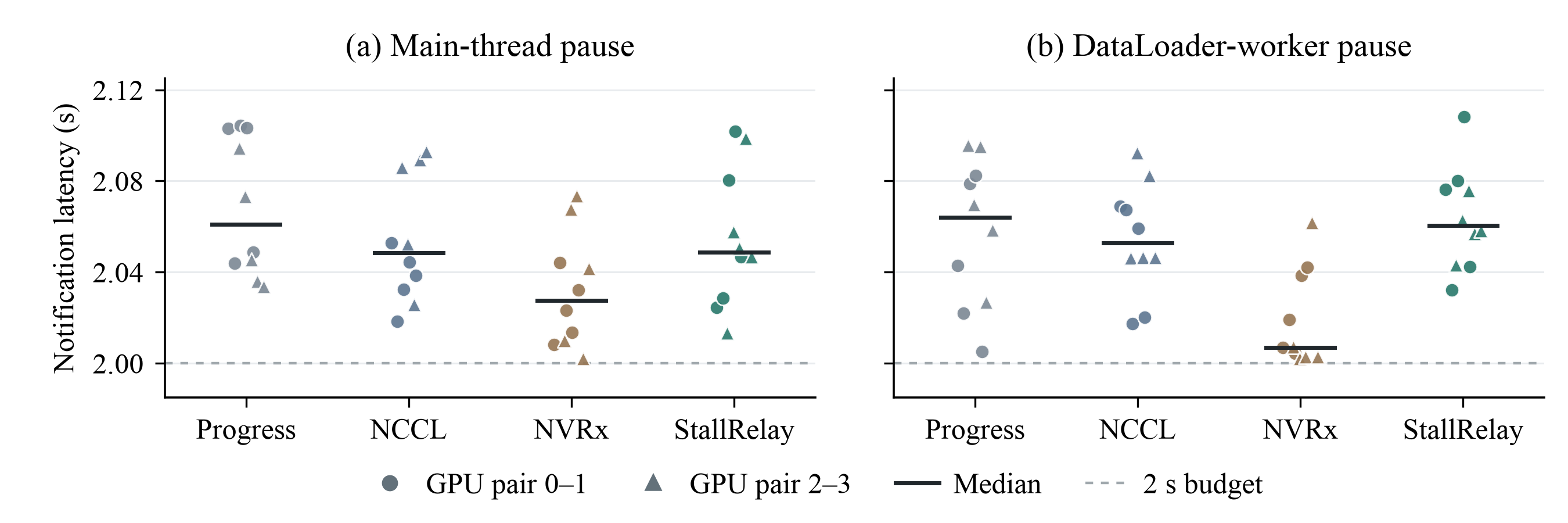}
\caption{Pause-notification latency over 10 independent launches per method. Circles and triangles distinguish device pairs; horizontal bars denote medians. Dashed lines show the 2~s budget; the vertical axis is restricted to its vicinity.}
\label{fig:transformer-latency}
\end{figure*}

All methods detect both pauses and remain alarm-free in normal runs.
Figure~\ref{fig:transformer-latency} shows notification near the 2~s budget, with no speed advantage for \sys{}.
Only \sys{} reports SUM/MAX mismatch within the window: median 68.6~ms, range 20.7--111.3~ms.
Training continues, so this is additional information rather than detection of a stall.

Another 80 independent launches compare ordinary PyTorch/NCCL with \texttt{DETAIL}.
Both detect all 10 cases each of delayed participation and shape mismatch, neither reports the 10 SUM/MAX mismatches, and normal reductions remain alarm-free.
\texttt{DETAIL} reports shape mismatch at a 15.8~ms median, showing prompt native detection of covered differences.
\sys{} adds coverage only for the evaluated fields and configurations.
Pause notifications may originate at waiting peers and do not establish root cause.
Flight Recorder retains records; its full offline analysis is excluded from the online comparison.

\subsection{Normal Operation and Timeout Configuration}
\label{sec:healthy-calibration}
\textbf{Slow phases and long tasks.}
Normal training, slow checkpointing, and slow evaluation remain alarm-free across 30 windows per condition and platform.
Checkpointing saves and synchronizes files, and evaluation executes forward passes; each phase is then padded to approximately 4~s.
Replacing the 8~s phase budget with a uniform 2~s threshold makes every checkpoint and evaluation window alarm.
Phase information prevents these declared normal operations from being assessed against the ordinary-training budget. On each platform, normal long tasks and delayed queues use the same approximately 4~s device workload; all 30 windows per condition produce alarms with a 2~s budget. Without experiment labels, a timeout cannot determine whether work meets application expectations.

\textbf{Independent calibration.}
The larger MLP is $4096\rightarrow4096\rightarrow4096$ with GELU; ResNet-18 uses $3\times128\times128$ inputs.
Both use SGD at 0.001 and device-resident batches, with 128/32 samples per rank.
Checkpoints save and synchronize actual files; evaluation runs 4, 8, or 16 forward passes without padding.

Three independent launches per workload each collect approximately 120~s of normal records.
For signal $s$, the maximum normal observation $M_s$ determines
$\tau_s=0.1\left\lceil\frac{\max(1.0,\;3M_s+0.2)}{0.1}\right\rceil$
in seconds.
Inputs include snapshot/progress age, phase age and duration, pending-marker age, call spans, and member-entry differences.
The rule is fixed before collection and uses no pause outcomes. Frozen validation uses disjoint seeds and checkpoint/evaluation cycles approximately every 30~s. Five additional launches per workload inject 4~s main-thread pauses; all are detected, with median latencies of 2.257 and 1.687~s.

\textbf{Sustained normal operation.}
Frozen MLP and ResNet-18 each run for approximately one hour on A800, completing 119 checkpoint saves and evaluations each.
With the original 10~s timeout, ResNet-18 runs for half an hour on each platform, with 29 saves and evaluations each.
None records alarms, discarded markers, or query errors.
All 40 normal Transformer jobs end with zero maximum cross-rank parameter difference.

Replaying fixed and frozen configurations on identical records detects all five pauses per workload, with no normal alarms and no observed false-alarm reduction from freezing.
Replay adds no independent runtime.

Three normal HCCL and three two-node ResNet-18 runs remain alarm-free.
Two-node DDP uses batch size eight per rank, 30 warmup and 40 measured steps, ending with zero maximum cross-rank parameter difference.
Three four-device A800 runs of 200 steps are likewise alarm-free, with all 240 sampled markers complete.
These observations do not estimate rare production false alarms.

\subsection{Result Delivery and Recovery Execution Isolation}
\label{sec:consumer-results}
\textbf{Blocked and failed handlers.}
Six independent consumers---record-only, type-based selection, slow, blocked, exception, and crash---process the same 30 events, totaling 180 invocations.
An A800 single-device job generates events through thirty 1.5~s main-thread pauses over 2,580 steps, with a 0.5~s threshold.
Slow handling waits 0.15~s; blocked handling attempts 30~s; the consumer's child-result timeout is 0.75~s.
Delivery ends at consumer entry; service includes validation, child startup, waiting, and cleanup.

\begin{figure*}[t]
\centering
\includegraphics[width=0.9\textwidth]{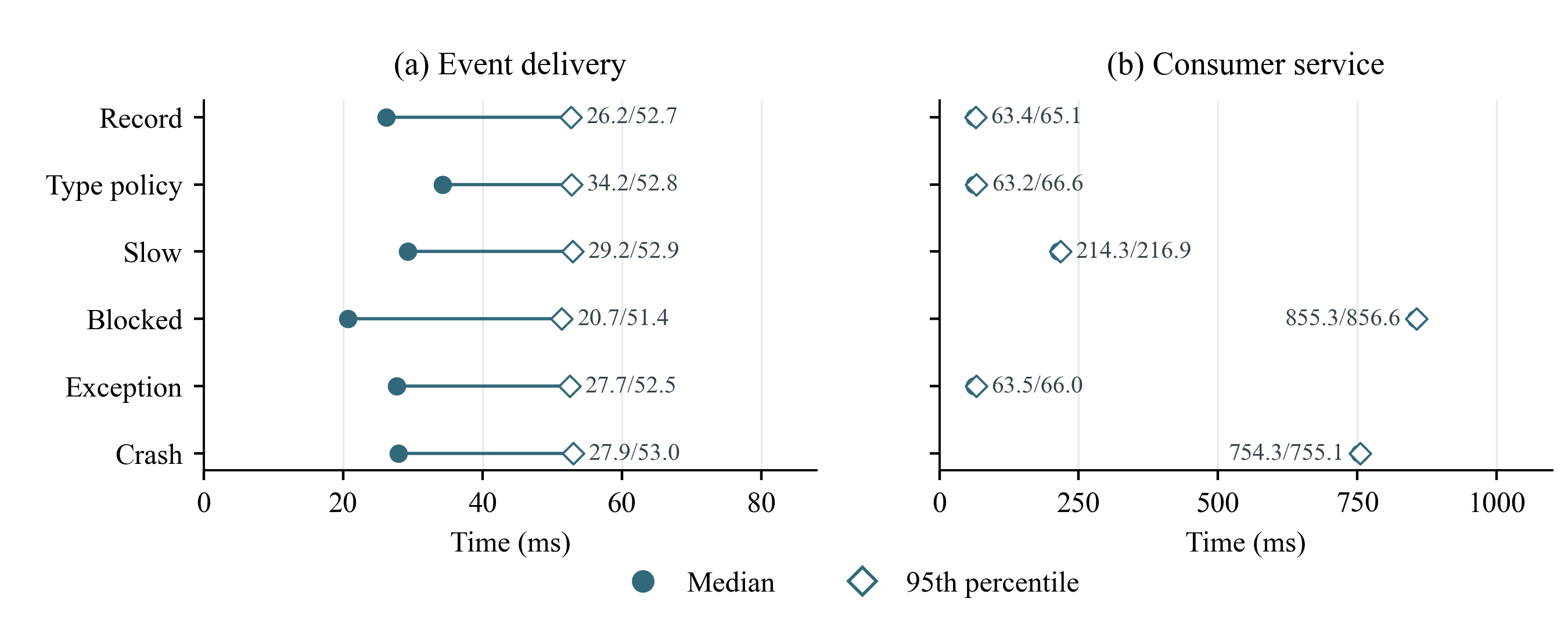}
\caption{Delivery and service times for six handlers processing the same 30 events. Filled circles and open diamonds denote medians and P95; labels give both in milliseconds.}
\label{fig:consumer-isolation}
\end{figure*}

Blocked and crashing handlers have much longer service than delivery times.
The maximum delivery latency is 56.2~ms; all 30 pauses still generate events at 0.492--0.586~s.
Handler failure does not prevent subsequent detection or delivery under this load.
The experiment does not quantify gains over synchronous execution.

\textbf{Validity and deduplication.}
We construct 30 variants of each type from real events.
Old-instance variants have refreshed timestamps but old identities: enabling instance checks gives zero invocations versus 30 without checks.
Expired, wrong-run, and insufficient-coverage variants invoke no handler.
Reopening the consumer database and resubmitting 30 processed events adds no invocations.

\textbf{History gaps and send backlog.}
Each constructed-event scenario has five independent runs.
Database-preserving restarts cause no gap; reconstruction and history eviction pause consumption until identity checks and an explicit cursor reset.
Repeated polling adds no invocations, and missing events are not reconstructed.

Five runs per send scenario confirm preferential retention of alarms under mixed input, although full queues can still discard alarms.
Overflow and oversized-record drop counts match losses and survive reopening. Retained records arrive after reconnection. In five real-text runs, a 6~s receiver pause causes no training-anomaly alarms; all training completes and send queues drain without drops.

\subsection{Application Recovery Policies and Training Restart}
\label{sec:checkpoint-results}
\textbf{Policy and validation.}
Detection uses 2~s queue/query thresholds; applications declare 6~s device-work and 12~s evaluation budgets.
The policy continues on confirmed completion within budget, requests restart after overrun if fresh evidence shows the same pending marker, and withholds automatic restart when queries are missing.
It reads neither injection labels nor target durations.

Recovery uses the small MLP with dropout 0.2, batch size 32 per rank, AdamW at 0.002, and StepLR decay 0.9 every seven steps.
Step 12 saves model, optimizer, scheduler, step, sampling position, and random-number state; a stall follows step 19.
Restart preserves backend and membership, reexecutes steps 13--40, and compares against an uninterrupted run with matched configuration and seed.

\begin{table*}[t]
\caption{Application policies and checkpoint restart. Latency runs from event generation until all restarted ranks complete their first resumed step, including budget waiting, shutdown, startup, and loading but excluding recovery of rolled-back progress. \textemdash{} denotes no restart.}
\label{tab:checkpoint-recovery}
\centering
\scalebox{0.9}{
\begin{tabular}{@{}p{0.13\textwidth}p{0.22\textwidth}rrrr@{}}
\toprule
Configuration & Scenario & Runs & \shortstack{Group\\restarts} & \shortstack{Median\\(s)} & \shortstack{Min--max\\(s)} \\
\midrule
A800, one device & Progress stall & 3 & 3 & 5.082 & $4.978$--$5.141$ \\
A800, one device & Device work within budget & 3 & 0 & \textemdash & \textemdash \\
A800, one device & Device work over budget & 3 & 3 & 9.315 & $9.048$--$9.786$ \\
A800, one device & Missing completion queries & 3 & 0 & \textemdash & \textemdash \\
A800, two devices & Progress stall & 5 & 5 & 15.503 & $15.281$--$15.884$ \\
Ascend, two devices & Progress stall & 3 & 3 & 30.145 & $29.466$--$30.555$ \\
\bottomrule
\end{tabular}}
\end{table*}

For 4~s work, the application waits within its 6~s budget; for 8~s work it requests restart after overrun; missing queries withhold restart.
Because 8~s work also finishes in finite time, this validates independent policy execution rather than superiority of restart over waiting.

Twenty instances produce 14 group restarts covering 22 restarted ranks.
All 28 final rank states match uninterrupted references tensor by tensor, with zero maximum model/optimizer difference and identical steps, sampling order, loss histories, and random-number states.
This result is limited to matched backend, precision, device count, seed, and operators; recovery targets training groups.

\subsection{Runtime Overhead}
\label{sec:overhead-results}
Two-device DDP uses the larger MLP and ResNet-18 with the normal-validation optimizers.
A800 keeps the normal batch sizes; Ascend uses 32/16 per rank.
Each fresh launch warms up for 30 steps and measures approximately 20~s, synchronizing device completion at both boundaries and excluding initialization and final parameter checks.

A800 uses 10 monitoring-on/off pairs per workload; Ascend uses six, with randomized order within pairs.
Monitoring includes heartbeats, probes, a caller-queue marker every 10 steps, agents, send queues, and receivers.
A800 retains mechanism heartbeat, scan, and timeout settings, queries completion every 0.05~s, and collects device status every 0.5~s.
Ascend retains its original 0.5~s heartbeat, 0.2~s scan, 10~s publication/progress/communication/queue timeouts, and 5~s query timeout, without device-status collection.

For paired throughput ratios $r_i=Q_{\mathrm{on},i}/Q_{\mathrm{off},i}$, reduction is
$D=100\left(1-\exp\left(\overline{\log r_i}\right)\right).$
A Student-$t$ interval on paired log ratios is transformed into a 95\% reduction interval.

\begin{table}[!th]
\caption{Paired throughput, reported as the geometric mean of global samples/s. $n$ counts independently launched monitoring-on/off pairs.}
\label{tab:overhead}
\centering
\scalebox{0.65}{
\begin{tabular}{lrrrrr}
\toprule
Platform/workload & $n$ & \shortstack{Monitoring\\off} & \shortstack{Monitoring\\on} & \shortstack{Reduction\\(\%)} & \shortstack{95\% CI\\(\%)} \\
\midrule
A800/MLP & 10 & 22388.3 & 22378.7 & 0.04 & $[-0.13,\ 0.21]$ \\
A800/ResNet-18 & 10 & 3220.5 & 3182.8 & 1.17 & $[-0.87,\ 3.17]$ \\
Ascend/MLP & 6 & 6843.5 & 6776.2 & 0.98 & $[0.76,\ 1.21]$ \\
Ascend/ResNet-18 & 6 & 1603.3 & 1585.4 & 1.12 & $[-2.66,\ 4.75]$ \\
\bottomrule
\end{tabular}}
\end{table}

Both A800 intervals include zero, so a consistent reduction is not established.
Ascend/MLP supports approximately 1\% overhead; ResNet-18 varies more.
These configuration-specific results are not a universal bound. Sampling every 0.5~s covers training, agents, receivers, and visible children.
Mean CPU increments for MLP/ResNet-18 are 0.10/0.12 cores on A800 and 0.05/0.09 on Ascend.
In the earlier half-hour normal runs, peak agent memory is 23.4/21.7~MiB. Five additional launches per workload under the same A800 configuration pause Rank~0 for 4~s after submission of step 40.
All pauses are detected; progress-event medians are 2.064/2.037~s and maxima 2.106/2.101~s.
Normal monitoring-on throughput windows remain alarm-free. This correspondence does not establish overhead for frozen configurations. The evaluation covers training-side and external injection, finite device waits, simulated device-status inputs, and checkpoint restart.
It excludes real hardware faults, kernel deadlocks, network-link failures, and long-term production operation.
Two-node and four-device results do not establish large-scale efficiency; recovery excludes device reset, permanent hardware repair, and elastic membership changes.

\section{Conclusion}
\sys{} separates system-level hang monitoring from application-defined recovery for distributed training. The monitoring side correlates runtime observations and reports detected conditions with target identity and evidence limits, explicitly retaining unknown when observations are unavailable. The application side combines these reports with training state and budgets to choose recovery actions, with handlers executed in isolated processes. Controlled experiments on A800 GPUs and Ascend NPUs demonstrate complementary detection coverage and checkpoint-consistent training restarts; handler-failure tests confirm that monitoring continues when handlers block or fail. This separation allows applications to change recovery policies while reusing the same monitoring system.

\clearpage
\bibliography{example_paper}
\bibliographystyle{mlsys2025}

\section{AI Usage Disclosure}
\label{sec:ai}
Large language models assisted with:
(i) discussing monitoring/recovery responsibilities, layered observations, and architecture, and searching and organizing literature;
(ii) discussing injection scenarios, baselines, ablations, statistical definitions, and recovery validation;
(iii) developing and modifying parts of the collection, detection, event, and recovery-interface code, experiment scripts, tests, and plotting code;
(iv) organizing archived results and calculating and checking statistics;
(v) translating and editing the English manuscript.

\end{document}